\documentclass[twocolumn,resetfootnote]{aastex701}
\usepackage{appendix}
\usepackage[utf8]{inputenc}
\usepackage[T1]{fontenc}

\begin{document}

\title{Probing Dynamics in a Pseudostreamer and Implications for the Solar Wind Origin in Large-Scale Coronal Structures}

\author[0000-0001-9035-3245]{Arpit Kumar Shrivastav}
\affiliation{Southwest Research Institute, 1301 Walnut Street Suite 400, Boulder, CO 80302, USA}
\email{arpit.shrivastav@swri.org}

\author[0000-0003-0583-0516]{Momchil E. Molnar}
\affiliation{Southwest Research Institute, 1301 Walnut Street Suite 400, Boulder, CO 80302, USA}
\email{}

\author[0009-0009-1355-5631]{Rohan Bose}
\affiliation{Aryabhatta Research Institute of Observational Sciences, Nainital, 263002, India}
\affiliation{Department of Physics, Indian Institute of Technology Roorkee, Roorkee-247667, Uttarakhand, India}
\email{rohannewone@gmail.com}  

\author[0000-0001-7016-7226]{Joseph E. Plowman}
\affiliation{Southwest Research Institute, 1301 Walnut Street Suite 400, Boulder, CO 80302, USA}
\email{}

\author[0000-0002-6954-2276]{Vaibhav Pant}
\affiliation{Department of Physics, Indian Institute of Technology, Delhi, New Delhi 110016, India}
\email{}

\author[0000-0002-9270-6785]{Lakshmi Pradeep Chitta}
\affiliation{Max-Planck-Institut für Sonnensystemforschung, Justus-von-Liebig-Weg 3, 37077 Göttingen, Germany}
\email{}

\author[0000-0001-8830-1200]{Donald M. Hassler}
\affiliation{Southwest Research Institute, 1301 Walnut Street Suite 400, Boulder, CO 80302, USA}
\email{}

\author[0000-0003-0256-9295]{Tania Varesano}
\affiliation{Southwest Research Institute, 1301 Walnut Street Suite 400, Boulder, CO 80302, USA}
\affiliation{Department of Aerospace Engineering Sciences, University of Colorado Boulder, Boulder, CO, USA}
\email{}

\author[0000-0001-8504-2725]{Ritesh Patel}
\affiliation{Southwest Research Institute, 1301 Walnut Street Suite 400, Boulder, CO 80302, USA}
\email{}

\author[0000-0002-0494-2025]{Daniel B. Seaton}
\affiliation{Southwest Research Institute, 1301 Walnut Street Suite 400, Boulder, CO 80302, USA}
\email{}

\author[0000-0003-4105-7364]{Marilena Mierla}
\affiliation{Solar-Terrestrial Centre of Excellence – SIDC, Royal Observatory of Belgium, Ringlaan -3- Av. Circulaire, 1180 Brussels, Belgium}
\affiliation{Institute of Geodynamics of the Romanian Academy, Bucharest, Romania}
\email{}

\author[0000-0003-4052-9462]{David Berghmans}
\affiliation{Solar-Terrestrial Centre of Excellence – SIDC, Royal Observatory of Belgium, Ringlaan -3- Av. Circulaire, 1180 Brussels, Belgium}
\email{}

\author[0000-0002-2542-9810]{Andrei N. Zhukov}
\affiliation{Solar-Terrestrial Centre of Excellence – SIDC, Royal Observatory of Belgium, Ringlaan -3- Av. Circulaire, 1180 Brussels, Belgium}
\affiliation{Skobeltsyn Institute of Nuclear Physics, Moscow State University, 119991 Moscow, Russia}
\email{}

\begin{abstract}

Large-scale coronal structures such as streamers and pseudostreamers are thought to be potential sources of a component of the slow solar wind, contributing to its structured and variable nature. However, the physical mechanisms by which plasma is released from these structures into the wind remain poorly understood. In this study, we investigate a pseudostreamer using a coordinated multi-instrument observation of Solar Orbiter. The Full Sun Imager (FSI) observed the pseudostreamer off-limb, while its footpoints were simultaneously captured by the High Resolution Imager (HRI\textsubscript{EUV}) and the Spectral Imaging of the Coronal Environment (SPICE). HRI\textsubscript{EUV} reveals periodic propagating disturbances (PDs) near the pseudostreamer base and boundary, with projected velocities of $27$--$250$~km~s$^{-1}$ and an average period of $11.6 \pm 2.4$~min. SPICE Doppler maps show blueshifts at the base, which we interpret as descending plasma after accounting for the inclination of the local magnetic field. Composition measurements from SPICE show coronal-like abundances and enhanced FIP bias at the base and along the boundary, identifying these regions as source locations of slow wind plasma in the pseudostreamer. FSI imaging additionally captures episodic downflows from the pseudostreamer cusp with speeds of $77 \pm 11$ and $190 \pm 50$~km~s$^{-1}$, consistent with interchange reconnection between the closed field structures and the surrounding open field. Our results indicate that plasma release from the pseudostreamer is driven by both the base dynamics and interchange reconnection near the cusp, suggesting that the coupled evolution of the inner and middle corona plays an important role in the generation of the solar wind.

\end{abstract}


\section{Introduction} 

The solar wind is a continuous stream of  charged particles that forms the heliosphere. The speed of solar wind exhibits a well-known bimodal distribution, consisting of a fast component (typically $>500$ km s$^{-1}$) and a slow component ($<450$ km s$^{-1}$).  In-situ observations have shown that the fast wind is relatively homogeneous in its plasma and magnetic properties \citep{1995Geiss,2002McComas}. In contrast, the slow wind displays substantial variability in elemental composition and magnetic field properties, suggesting contributions from multiple and possibly different source regions in the corona \citep{2000Zurbuchen,2002Zurbuchen,2007Zurbuchen}. While the fast solar wind is broadly accepted to originate from coronal holes, the source regions and formation mechanisms of the slow solar wind remain considerably less understood \citep{2016Abbo,2020Viall,2024Wang}.

The large-scale coronal structures, such as helmet streamers and pseudostreamers, are considered as potential sources for the slow solar wind \citep{2007Wang, 2016Abbo}. Pseudostreamers are formed at the interface of like-polarity magnetic fields, while helmet streamers are enclosed by opposite polarity magnetic fields. During solar minimum, the slow solar wind is largely confined to the equatorial region and is primarily associated with the streamer belt, which encompasses helmet streamers and the heliospheric current sheet (HCS) \citep{2008McComas}. In contrast, during solar maximum, the slow wind spans a significantly broader latitudinal range, reflecting the increased complexity of the global magnetic topology in shaping its origin. During periods of increased solar activity, the slow solar wind is frequently observed to originate from regions far from the HCS, emerging from topologies such as pseudostreamers  \citep{2011Antiochos,2012Wang,2019Wang}.  

These large-scale structures remain distinguishable up to several solar radii into the extended solar corona, and solar wind outflows have been observed in them using coronagraphic observations of the middle and outer corona \citep{2021Lee,2024Alzate}. In the middle corona, the off-limb EUV observations reveal that reconfigurations of coronal magnetic structures are frequently accompanied by solar wind outflows, indicating that magnetic reconnection plays a key role in solar wind generation \citep{2021SeatonNatAs}. In particular, outflows and downflows observed in helmet streamer and pseudostreamer topologies have been linked to Separatrix Web (S-web), which manifests as complex, elongated interacting EUV structures extending into the middle corona \citep{2023Chitta_sweb}. Within this web, the magnetic connectivity changes rapidly across narrow corridors of high squashing factor ($Q$), facilitating the release of plasma through interchange reconnection \citep{2011Antiochos}. Furthermore, the cusp regions of these large-scale structures are also potential sites of interchange reconnections and origin of slow wind \citep{2025Sahel}, yet the dynamics occurring near these cusps require detailed investigation using observations to understand the underlying physical mechanisms. 

Large-scale magnetic topologies are often associated with coronal structures such as active regions and low-latitude coronal holes. In the low corona, high-resolution coronal imaging and spectroscopy offer insights into the nature of upflows and their contribution to the solar wind \citep{sakao_continuous_2007, harra_outflows_2008,2020ApJ...903...68P,2025A&A...701A.205Z}. For instance, propagating disturbances (PDs) are frequently detected along the peripheries of active regions and are believed to facilitate the transport of mass and energy into the upper atmosphere \citep{2009Wang, 2012McIntosh}. Simultaneous spectroscopic measurements often reveal components of blueshifts that are persistent in coronal lines. It should be noted that not all upflows will end up contributing to solar wind \citep{2012Boutry,2016Edwards}. Several studies have linked these PDs to the upflows by detecting faint blueward asymmetries in spectral line profiles \citep{2011Tian, 2012McIntosh}.  However, the mechanisms by which plasma from the low corona is channeled into pseudostreamers or helmet streamers, and the extent to which small-scale dynamics at the base of these structures contribute to solar wind, are not yet fully understood.

Spectroscopic observations further reveal elevated first ionization potential (FIP) bias and coronal abundance signatures at the peripheries of active regions \citep{2011Brooks, 2015Brooks, 2016Edwards}, suggesting that AR upflows and PDs may supply plasma to the slow solar wind. However, this is not always the case. \cite{2023Harra} reported upflows from sunspot penumbrae that showed photospheric FIP bias, in an active region enclosed by a pseudostreamer. Overall, the connection between abundance measurements in the low corona and the large-scale magnetic topology in the middle corona remains largely unexplored. This connection is essential for understanding at which coronal heights the slow wind is produced within the pseudostreamer and its implication for in-situ observed slow wind from the same structures. 

The multi-instrument suite on the Solar Orbiter mission \citep{2020Muller} presents a unique opportunity to probe these connections in unprecedented detail by providing simultaneous observations of both the inner and middle corona. In this study, we investigate the activity and composition near the footpoints of a pseudostreamer along with the dynamics near its cusp to better understand the generation of the slow solar wind in these large-scale structures. 

\begin{figure*}
    \centering
    \includegraphics[width=1\linewidth,clip,trim=0cm 1cm 0cm 0cm]{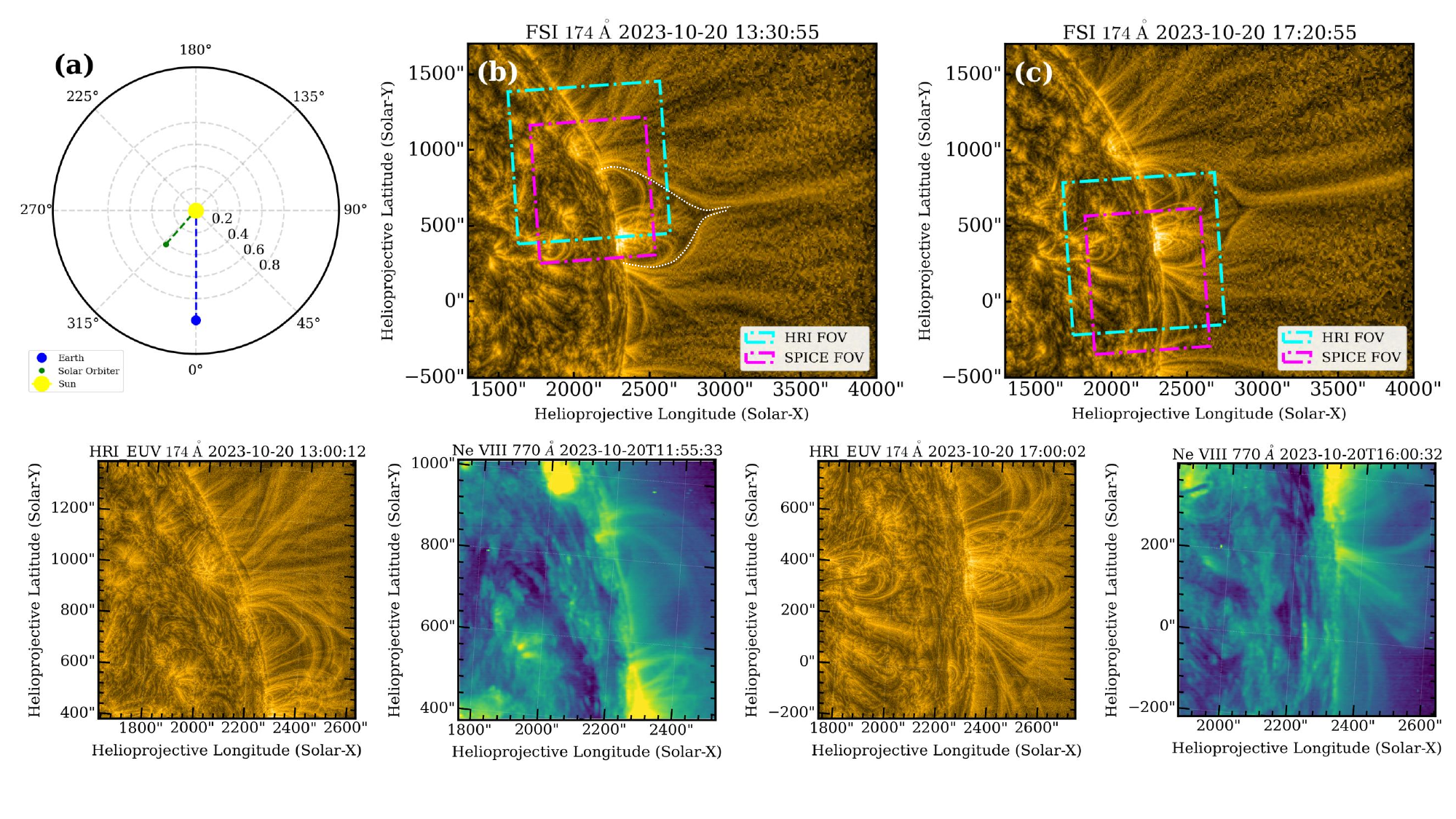}
    \caption{Overview of the observations. Top row: Panel (a) shows the position of Solar Orbiter relative to the Sun–Earth line during the observations. The cyan and magenta boxes in panels (b) and (c) indicate the fields of view (FOVs) of  HRI\textsubscript{EUV} and SPICE, respectively, which targeted different boundaries of the pseudostreamer at different times. The white dashed lines indicates the boundary between the closed-field dome
    and the surrounding open-field region. Bottom row: Context views from  HRI\textsubscript{EUV} and SPICE corresponding to the FOVs shown in the top row. For SPICE, only the intensity map of the Ne VIII 770 spectral line is displayed. The animation of the pseudostreamer evolution in FSI timeseries is attached with the online version of the publication. Movie Link: \href{https://drive.google.com/file/d/16TD6esxm258PflTIkPVKmY2GiBD-DFT3/view?usp=sharing}{here.}}
    \label{fig:fig1_fsi_context}
\end{figure*}

\section{Observations \& Data } \label{sec:obs_data}
The observations analyzed in this study are acquired by Solar Orbiter on 2023 October 20 during two distinct time intervals. These observations were conducted as part of the L\_BOTH\_HRES\_LCAD\_CH-Boundary-Expansion Solar Orbiter Observing Plan (SOOP) \citep{2020Zouganelis}, designed to investigate the release mechanisms of the slow solar wind at an open-closed magnetic field boundary. During this period, Solar Orbiter was located at a heliocentric distance of 0.41\,au and was positioned 41.8° east of the Sun–Earth line (Figure~\ref{fig:fig1_fsi_context}a).

For large-scale coronal context and dynamics in the middle corona, we utilize images from the Full Sun Imager (FSI) of the Extreme Ultraviolet Imager \citep[EUI; ][]{2020Rochus}, which observes the corona in the 174\,\AA\ and 304\,\AA\ passbands. In this work, we focus exclusively on the FSI 174 \AA\ channel, which is sensitive to coronal plasma at $\sim$1\,MK and provides better visibility of the pseudostreamer structures and their dynamics in the middle corona compared to the 304 \AA\ channel, which primarily samples cooler transition region plasma. The FSI 174 \AA\ observations have a cadence of 10 minutes and cover the field of view (FOV) of $\sim$5.7\,R$_{\odot}$.  The pseudostreamer analyzed here is clearly visible in the FSI images on the west limb shown in Figures~\ref{fig:fig1_fsi_context}(b) and (c). The ray-like structure extending from the cusp region of the pseudostreamer to the middle corona seen in these images are the stalk of the pseudostreamer.

To investigate the dynamics at the base of the pseudostreamer, we use high-resolution imaging observations from the High Resolution Imager (HRI\textsubscript{EUV}) of EUI, together with coordinated spectroscopic observations from the Spectral Imaging of the Coronal Environment \citep[SPICE;][]{2020SPICE_Consortium} instrument. Both instruments observed the footpoint and base regions of the pseudostreamer, sampling two distinct legs of the structure, which we refer to as Footpoints 1 and 2 (FP1 and 2) hereafter (see Figures~\ref{fig:fig1_fsi_context}(b) and (c)). 

\begin{figure*}
    \centering
    \includegraphics[width=1\linewidth,clip,trim=0cm 0cm 0cm 0cm]{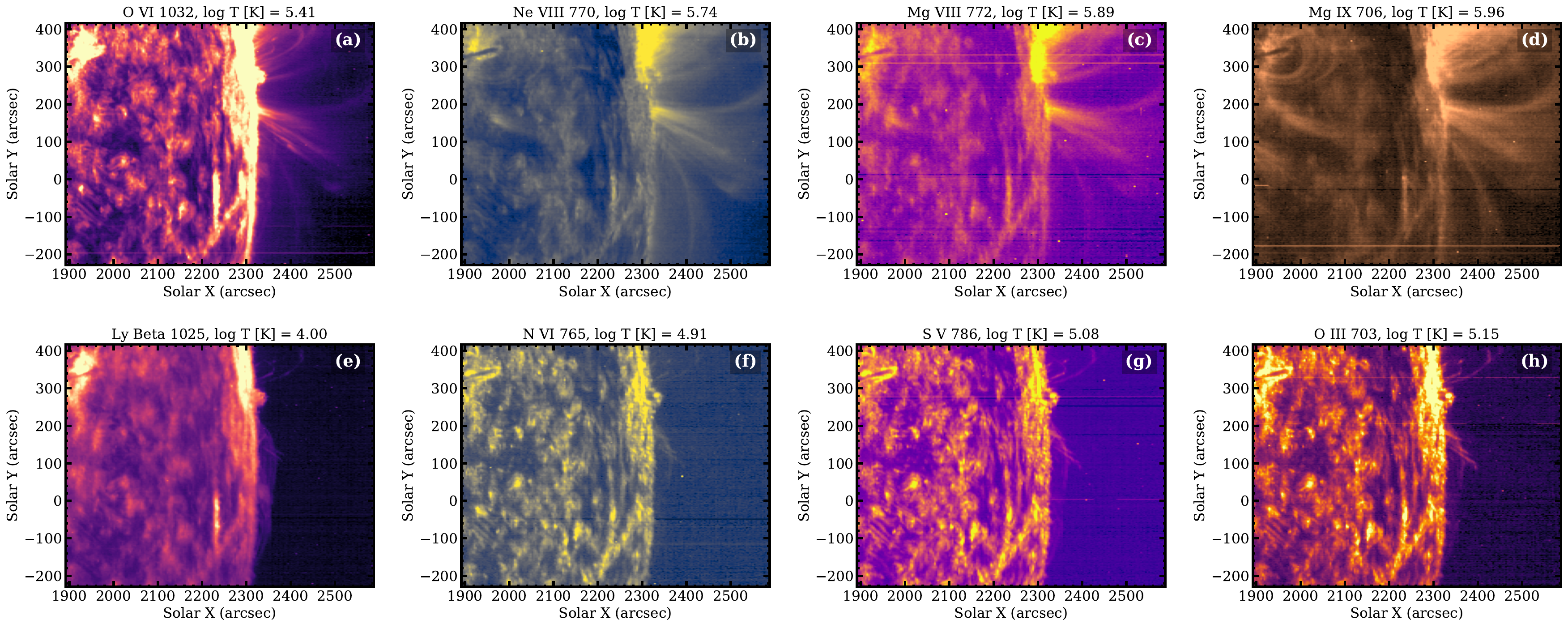}
    \caption{SPICE spectral line intensities near pseudostreamer footpoint for FP2. Panels (a)–(d) represent raster images obtained at peak wavelengths in coronal and upper transition region lines ($\log T \approx 5.42\text{--}5.96$). Conversely, panels (e)–(h) show cooler chromospheric and transition region emission ($\log T \approx 4.00\text{--}5.15$).}
    \label{fig:fig4_spice_rasters}
\end{figure*}

HRI\textsubscript{EUV} observed the pseudostreamer boundary near FP1 between 13:00–14:00 UT and FP2 between 17:00–18:00 UT, with a cadence of 10 seconds and a spatial sampling of 146 km per pixel. SPICE obtained rasters covering multiple spectral lines formed over chromospheric to coronal temperatures, observing FP1 from 11:55–15:08 UT and FP2 from 16:00–19:13 UT, with an exposure time of 60 seconds. The slit width for the observation was 4$\arcsec$ and the rasters have 192 steps covering 768 $\arcsec$ along the slit direction. The bottom panel in Figure \ref{fig:fig1_fsi_context} shows the intensities from FP1 and FP2 as observed in HRI\textsubscript{EUV} and SPICE. 

We also utilize observations from the Solar Dynamics Observatory (SDO). Line-of-sight (LOS) magnetograms from the Helioseismic and Magnetic Imager \citep[HMI;][]{2012Scherrer} are used for magnetic field extrapolations, while 171~\AA{} observations from the Atmospheric Imaging Assembly \citep[AIA;][]{2012Lemen} provide coronal context and constrain the magnetic field reconstruction.

\subsection{Overview of SPICE observations of Pseudostreamer Footpoints}

The SPICE rasters obtained near the pseudostreamer footpoints sample emission in spectral lines formed over a broad temperature range, from log T (K)$\sim$4 to 6. Figure~\ref{fig:fig4_spice_rasters} shows intensity maps at the line peak for the selected lines from raster observations. Lines formed at the transition region and coronal temperatures (log T = 5.41--5.96) clearly reveal well-structured coronal loops and the boundaries of the pseudostreamer, indicating that the strands outlining these boundaries are multi-thermal in nature. These intensity maps also delineate the pseudostreamer’s base structures, showing diverging fan rays that can guide plasma into the upper corona. In contrast, lower-temperature lines (log T = 4.00–5.15) show emission mainly confined close to the limb, indicating the presence of chromospheric and lower-transition-region plasma at the pseudostreamer footpoint. The horizontal bright and dark streaks in the SPICE rasters arise from residual imperfections in the flat-field corrections and from cosmic-ray hits on the detector. These artifacts are partially mitigated by applying a median filter in the spatial and wavelength dimensions based on the sigma clipping\footnote{\url{https://github.com/solo-spice/sospice/blob/main/sospice/util/sigma_clipping.py}}, though some residual streaks remain in the rasters.

\begin{figure*}
    \centering
    \includegraphics[width=1\linewidth,clip,trim=0cm 0cm 0cm 0cm]{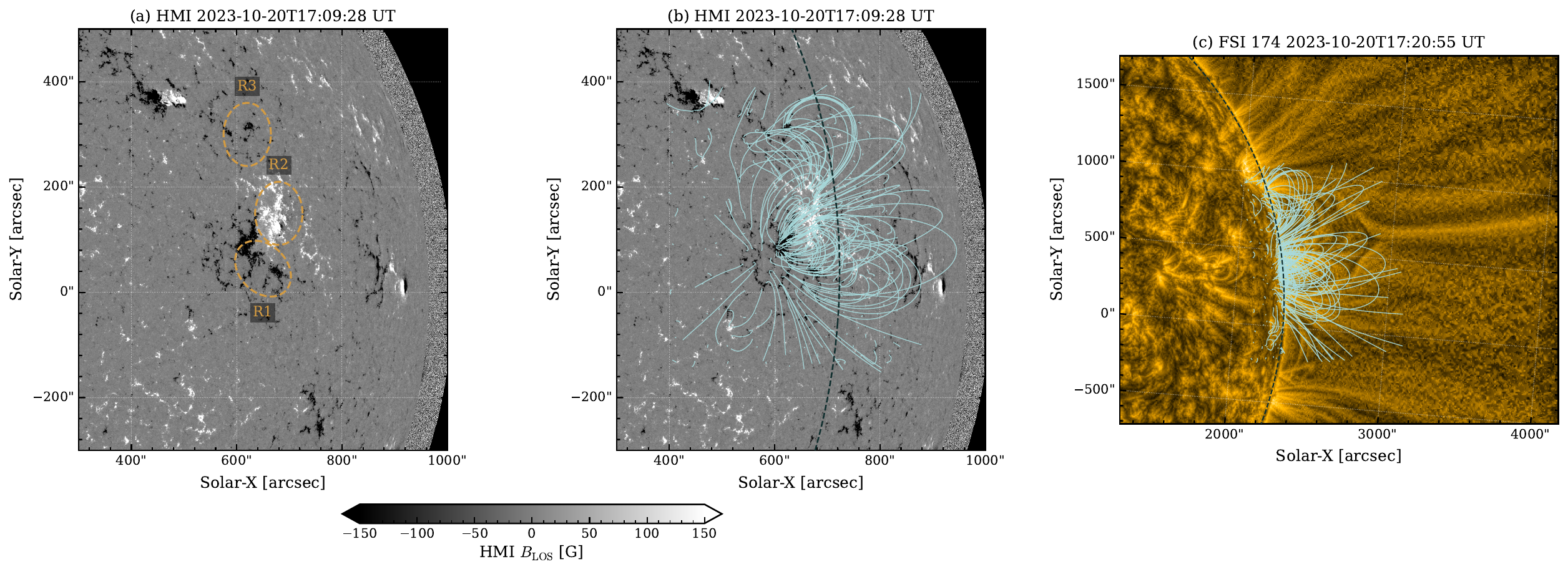}
    \caption{Magnetic topology of the observed pseudostreamer. (a) HMI LOS observations showing the photospheric magnetic field underlying the pseudostreamer. (b) Representative magnetic field lines obtained from the LFFF extrapolation overlaid on the HMI magnetogram. (c) The extrapolated magnetic field lines reprojected to the Solar Orbiter viewing geometry and overlaid on the FSI 174 image. The dashed curved line in panel (b) indicates the limb observed by FSI in panel (c). }
    \label{fig:PS_magnetic_topology}
\end{figure*}

\section{Analysis \& Results} \label{sec:analysis}

\subsection{Magnetic topology of the pseudostreamer} \label{sec:PS_magnetic_topology}

We first examine the underlying magnetic configuration of the observed structure to establish its identification as a pseudostreamer. Figure~\ref{fig:PS_magnetic_topology}(a) shows the HMI LOS magnetogram corresponding to the time of the FSI observations. The photospheric magnetic field underlying the structure exhibits an alternating polarity distribution. In particular, the regions labeled R1, R2, and R3 are dominated by negative, positive, and negative magnetic polarities, respectively. This $-/+/-$ polarity configuration is characteristic of the photospheric magnetic configuration underlying a pseudostreamer, where closed magnetic loops lie beneath a separatrix dome, with like-polarity open magnetic flux on either side. 

To further examine the coronal magnetic configuration, we perform a linear force-free field (LFFF) extrapolation as part of the Coronal Reconstruction Onto B-Aligned Regions method \citep[CROBAR;][]{2023Plowman_crobar1, 2026Plowman_crobar2}. CROBAR utilizes the LOS magnetogram to construct an LFFF extrapolation and provides the magnetic skeleton of the coronal structure. The reconstructed volume is subsequently divided into field-aligned regions, where each voxel is assigned to its nearest traced magnetic field line. An analytic emission profile is then associated with each region and combined with the corresponding temperature response to generate a forward model. The LFFF extrapolation contains the force-free parameter $\alpha$, which controls the degree of magnetic twist in the extrapolated field. We vary $\alpha$ between $-10.0$ and $10.0$ turn\,Gm$^{-1}$ and compare the CROBAR reconstructed emission with the observed AIA 171~\AA\ emission. The minimum $\chi^2$ is obtained for $\alpha=-7.5$ turn Gm$^{-1}$, which is adopted for the magnetic field extrapolation presented here.


Figure~\ref{fig:PS_magnetic_topology}(b) shows representative extrapolated field lines overlaid on the HMI magnetogram. The field lines connect the alternating magnetic polarity regions and form the large-scale coronal magnetic configuration above the underlying photospheric field. To compare this magnetic configuration with the observed pseudostreamer morphology, the extrapolated field lines are reprojected to the Solar Orbiter viewing geometry and overlaid on the FSI 174~\AA\ image in Figure~\ref{fig:PS_magnetic_topology}(c). The extrapolated magnetic structures shows close resemblance to the large-scale geometry of the pseudostreamer observed by FSI, including the closed field configuration inside the extended boundary. Together, the alternating $-/+/-$ photospheric magnetic polarity distribution and the corresponding extrapolated coronal field support the identification of the observed large-scale EUV structure as a pseudostreamer.

\subsection{Propagating Disturbances (PDs) at the base in the inner corona}

Pseudostreamers have been reported to host outflows in coronagraphic observations \citep{2007Wang, 2012Wang}. To investigate the role the base dynamics in driving outflows from inner to middle corona, we focus on the EUV structures rooted near the open-closed boundary of the pseudostreamer. This particular pseudostreamer shows a clear separation between open and closed field lines, indicated by the white dashed line in Figure~\ref{fig:fig1_fsi_context} (a). 

\begin{figure*}
    \centering
    \includegraphics[width=1\linewidth,clip,trim=0cm 0cm 0cm 0cm]{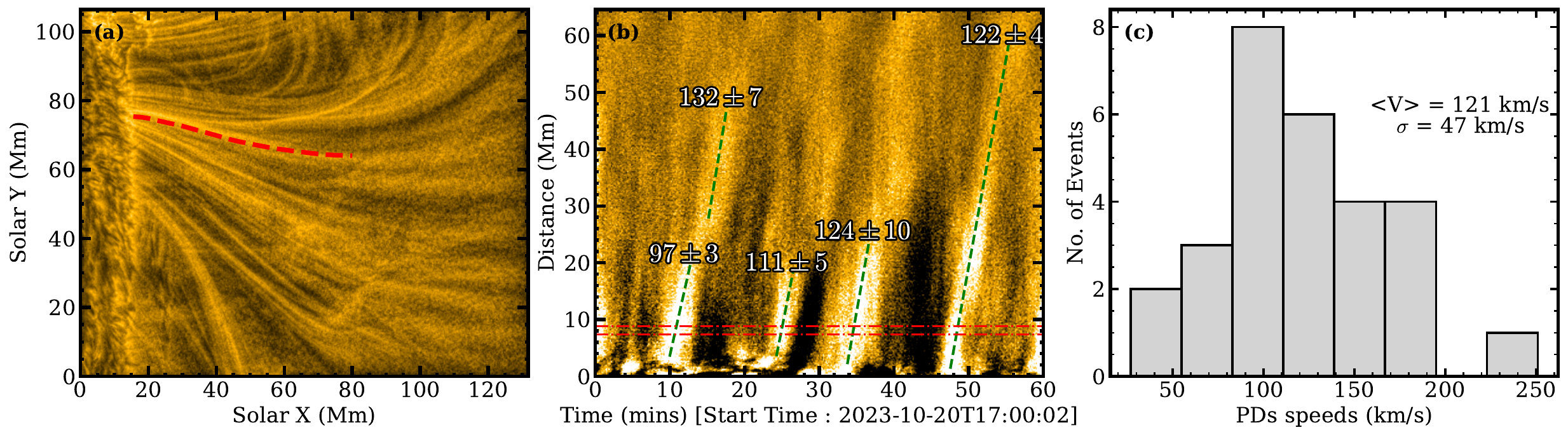}
    \caption{Detection of propagating disturbances (PDs). (a) A region of interest (ROI) from HRI\textsubscript{EUV} near FP2, with the artificial slit indicated by the red dashed line. (b) Time–distance map revealing the onset of PDs. (c) Distribution of PD speeds estimated near FP1 and FP2 within the pseudostreamer.}
    \label{fig:fig2_PDs_HRI}
\end{figure*}

To better visualize individual strands and for display purposes, we contrast enhance the HRI\textsubscript{EUV} images using a wavelet-optimized whitening technique \citep[WOW,][]{2023fredric_wow}.  We place artificial slits along several strands and construct time--distance maps along these slits. In FSI observations, these strands appear to be open-field structures that define the pseudostreamer boundary and come together to form the extended stalk at higher altitudes. One example slit and its corresponding time--distance ($x-t$) map are shown in Figure~\ref{fig:fig2_PDs_HRI} (a) and (b). The $x-t$ maps are further enhanced by subtracting a background constructed from the same map smoothed with a 25-minute boxcar window. Removing the background helps reveal faint propagating features. Using this approach, we find several slanted ridges in the $x-t$ maps, where the slope of these ridges reveals their speeds. We interpret these ridges as clear signatures of propagating disturbances (PDs) along multiple open strands near FP1 and FP2. We estimate the PD speeds by measuring the slopes of the ridges in the $x-t$ maps. Specifically, we fit the intensity profile perpendicular to each ridge with a Gaussian function and track the Gaussian peak at successive positions along the ridge. We then fit these peak positions with a linear function, and the slope gives the PD speed. We repeat this process for several strands near FP1 and FP2.  The resulting speeds span 27--250 km s$^{-1}$ as shown in Figure \ref{fig:fig2_PDs_HRI} (c). The speed distribution is shown in Figure~\ref{fig:fig2_PDs_HRI} (c), with an average speed of 121$\pm$47 km s$^{-1}$. We note that these velocities represent projected speeds in the plane of the sky and may therefore underestimate the actual propagation speeds depending on the inclination of the structures. Hence, these measurements provide lower limits on the true PD speeds. These PDs are visible up to a distance of $\sim$100~Mm in a few $x-t$ maps. For comparison, PDs in polar plumes have been reported to reach heights of up to $\sim$180 Mm \citep{2011KrishnaPrasad}, which is larger than the distances measured for the open strands in this pseudostreamer.

PDs with comparable speeds have previously been reported in various coronal structures, including coronal fan loops near active region boundaries, on-disk plumes, and polar plumes \citep{2006Marsh,1998DeForest,2011KrishnaPrasad,2012Kiddie,2025Baweja}. We also examined neighboring coronal structures away from the pseudostreamer boundary. We found that some neighboring regions do not exhibit clear signatures of PDs, whereas PDs are observed along other on-disk structures in the HRI\textsubscript{EUV} FOV.

\begin{figure*}
    \centering
    \includegraphics[width=1\linewidth,clip,trim=0cm 0cm 0cm 0cm]{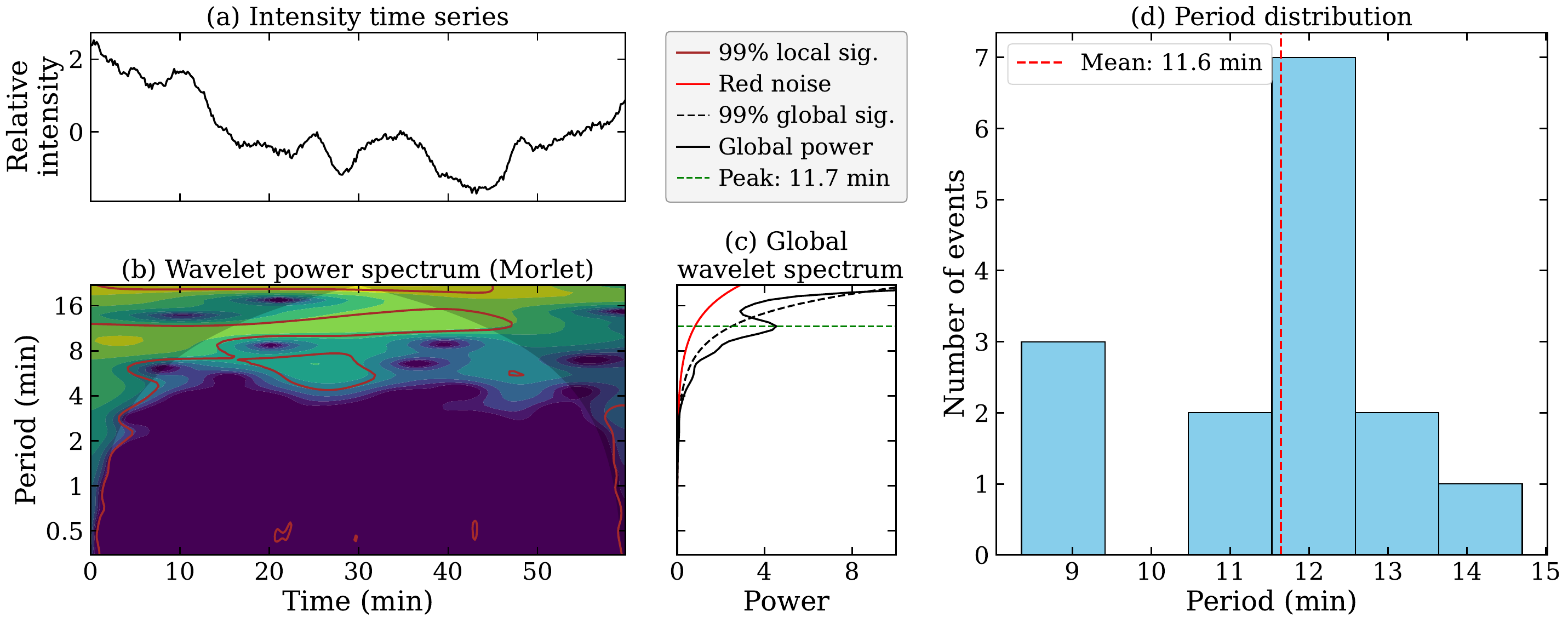}
    \caption{PD periodicity from wavelet analysis. (a) Time series of the raw intensities (no background subtraction), averaged across the red dashed line shown in Figure~\ref{fig:fig2_PDs_HRI}. (b) Morlet wavelet power spectrum \citep{1998Torrence} with 99\% local significance contours. (c) Global wavelet spectrum with the 99\% global significance level, the dominant period is $P_{\rm max,power}=11.7$ mins.
}
    \label{fig:fig3_PDs_periodic}
\end{figure*}

\subsection{Periodic nature of PDs}

The $x-t$ maps shown in Figure~\ref{fig:fig2_PDs_HRI} (b) suggest that the PD ridges recur in time, indicating that the disturbances may have an associated periodic component. Previous studies have suggested different drivers in different coronal regions of the solar atmosphere that may give rise to PDs with periodic nature \citep{banerjee_magnetohydrodynamic_2021}. Proposed drivers include photospheric p-modes \citep{2006Marsh, 2015KrishnaPrasad}, small-scale explosive events and spicules in the lower corona \citep{2011Nishizuka, 2014Tian, 2015Samanta,2019Samanta}. To quantify the associated periodicities of PDs, we extract a light curve by averaging the intensities across the location marked by the red dashed line in Figure~\ref{fig:fig2_PDs_HRI} (b). For the periodicity analysis, we use the raw intensities without background subtraction (unlike the background-subtracted $x-t$ map shown in Figure~\ref{fig:fig2_PDs_HRI} (b)). The background subtraction detrends the time series which can introduce spurious periodicities \citep{2016Auchere}.  We analyze this time series using a Morlet wavelet transform \citep{1998Torrence}. The wavelet power spectrum is evaluated against a red-noise background (red-noise spectrum). The 99\% local significance contours highlight the time--period regions where the power exceeds the red-noise background. We also compute the global wavelet spectrum (time-averaged wavelet power at each period) and its 99\% global significance level, shown in Figure~\ref{fig:fig3_PDs_periodic}(c). The global significance is obtained by comparing the global spectrum to the expected red-noise background using a $\chi^2$ test at the 99\% confidence level \citep{1998Torrence}. The dominant periodicity is then taken from the peak in the global wavelet spectrum, with $P_{\rm max,peak}=11.7$ minutes for the case shown in Figure \ref{fig:fig3_PDs_periodic}. 

We estimate the periodicities of the PDs near FP1 and FP2. The measured periods span 8.6--13.8 min, with an average of 11.6$\pm$2.4 min. These values, clustered around $\sim$12 minutes, are consistent with the periods commonly reported for PDs in a variety of coronal structures. For example, \citet{2014Prasad} studied slow waves in on-disk sunspot loops as well as in polar plume and interplume regions and found broad distribution of periodicities ranging from $\sim$3 to 30 minutes. Notably, within this broad spectrum, they detected distinct peaks in the 11--14 minute range in polar plumes and interplume regions, which closely matches range observed in the pseudostreamer boundaries in this study. Unlike the measured propagation speeds, these periodicities are not expected to be significantly affected by projection, as they are determined from the temporal recurrence of the PDs at a given location. Projection mainly affects the apparent propagation distance and speed rather than the time interval between successive disturbances.

\subsection{Estimation of Doppler velocities at the base of the pseudostreamer}

We utilize spectroscopic observation from SPICE to obtain the Doppler velocities near the base of the pseudostreamer. The derivation of reliable Doppler velocities from SPICE is challenging due to its non-ideal Point Spread Function (PSF), which exhibits significant astigmatism and tilt relative to the spectral axis. Previous efforts to correct these artifacts, such as the regularization method by \cite{2023Plowman}, focused primarily on the detector plane ($y-\lambda$) and treated the inversion as a static problem. While \cite{2023Plowman} successfully corrected $y-\lambda$ artifacts, the matrix inversion approach is computationally intensive for full 3D corrections and cannot easily account for artifacts in the raster scan direction ($x-\lambda$) due to the temporal variation between slit positions. To address these challenges and mitigate the ``aliasing" of intensity gradients into spurious Doppler signals, we utilized the updated correction framework described by \cite{2025Plowman}. Unlike the previous matrix inversion technique, this method treats the PSF distortion as a geometric skew in the spectral cube. We applied compensatory, wavelength-dependent spatial shifts simultaneously to the $x$ and $y$ dimensions of the raster data, parametrized by linear coefficients ($\Delta x, \Delta y$). These shift parameters were optimized to minimize the standard deviation of the Doppler residuals in the raster FOV, effectively removing the spurious Doppler signals. This framework was applied to the SPICE rasters of the pseudostreamer footpoints (FP1 and FP2).

The rest wavelength used for calculating the Doppler shift is obtained as the median of the center wavelength of the spectral lines across the entire FOV \citep{2025Plowman}. In addition, the Doppler velocity across the FOV exhibits a systematic trend along the scan direction, which is removed by fitting a plane and subtracting it from the Doppler maps \citep{2025Plowman}. Such a plane fitting, however, becomes unreliable when the underlying data are dominated by noise.

\begin{figure*}
    \centering
    \includegraphics[width=1\linewidth,clip,trim=0cm 0cm 0cm 0cm]{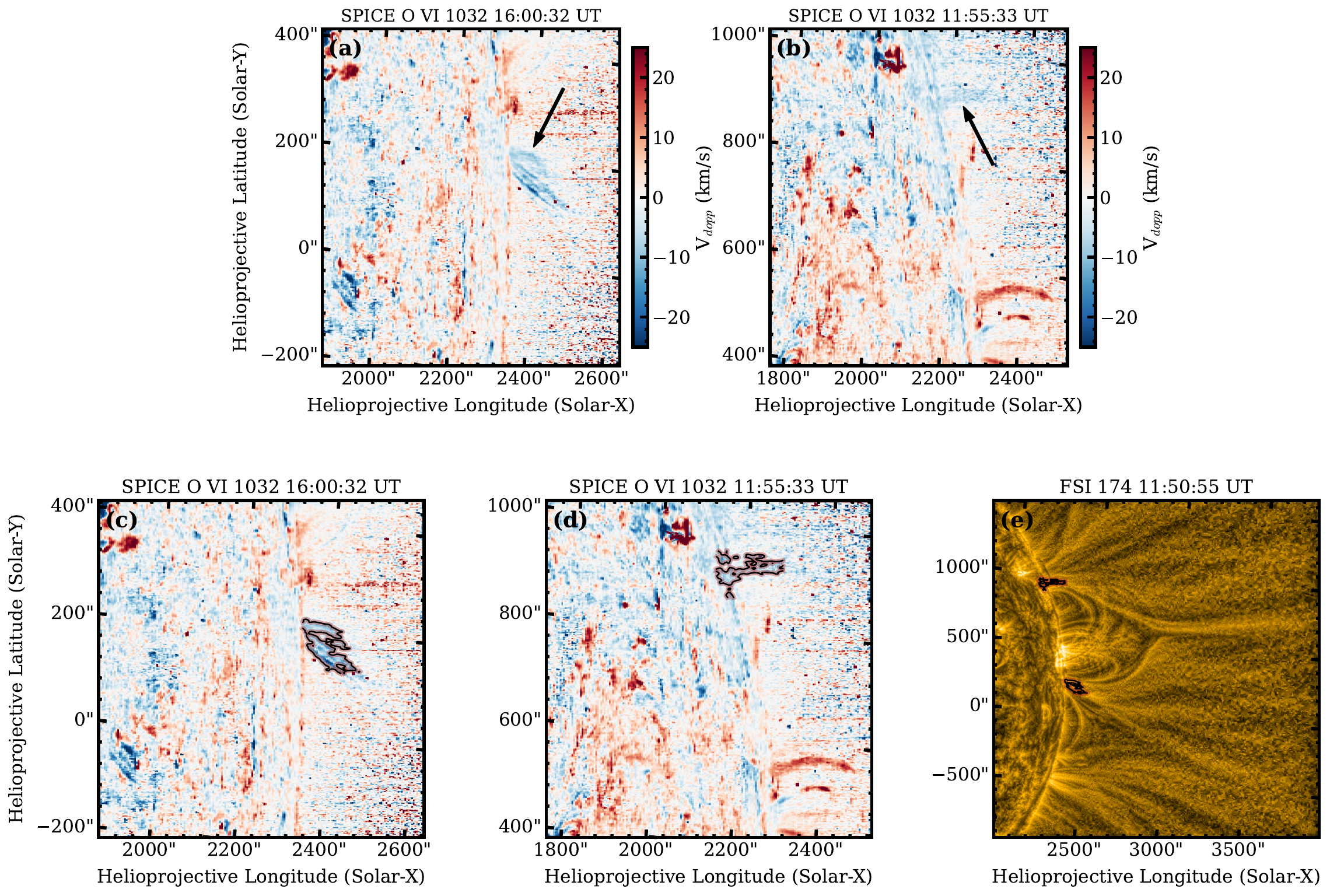}
    \caption{SPICE Doppler velocity maps. Panels (a) and (b) present SPICE Doppler maps for O VI 1032\,AA\ spectral line near FP1 and FP2 respectively. The contours of velocity greater than $-5\text{ km/s}$ from the O VI map are shown in (c) and (d) panels which are also overlaid on the FSI 174 \AA\ image in (e).}
    \label{fig:fig5_spice_dopp}
\end{figure*}

Figure \ref{fig:fig5_spice_dopp} (a) and (b) present Doppler velocity maps derived from the O VI 1032 \AA\ spectral line for FP1 and FP2. The black arrows highlight regions of blueshifted plasma in both of the rasters near the base of the pseudostreamer. In panel (c) and (d), black contours represent a Doppler velocity of -5 km/s or higher. To understand their precise spatial context and connection to large-scale structures, these contours are overplotted on the pseudostreamer in panel (e). These blueshifts are located at the pseudostreamer base, occurring near the boundary and the segments of the open magnetic field lines. Doppler maps from \ion{Ne}{8} 770, \ion{Mg}{9} 706, and \ion{Mg}{8} 772 spectral lines are not shown, as the weak off-limb signal produced noisy Doppler measurements and prevented reliable Doppler trend subtraction. Since the pseudostreamer is observed at the limb, interpreting the Doppler shifts in terms of downflows or outflows is not a straightforward task. This limitation motivates us to obtain inclination angles of the fieldlines comprising this coronal structure, which is discussed in the next section.

\subsection{Interpretation of Doppler velocities using LFFF extrapolations}

\begin{figure*}
    \centering
    \includegraphics[width=1\linewidth,clip,trim=0cm 0cm 0cm 0cm]{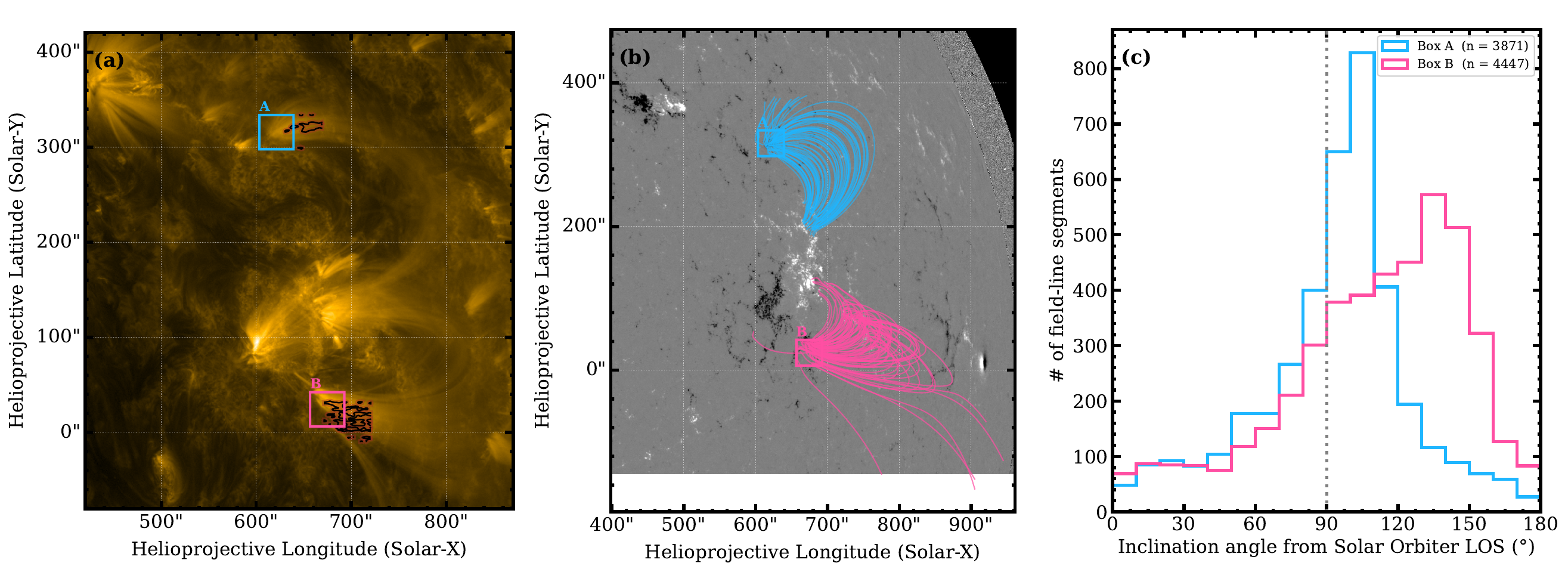}
    \caption{Inclination of the field lines anchored at the pseudostreamer footpoints. (a) AIA 171 \AA\ image overlaid with reprojected SPICE O VI 1032 Å Doppler contours from Figure~\ref{fig:fig5_spice_dopp}, marking the regions where the blueshift signature is detected. (b) Extrapolated field lines anchored in Box A (cyan) and Box B (magenta), traced outward from the photospheric footpoints. (c) Distribution of angles between local tangent to field lines and the Solar Orbiter line of sight, computed from segments within 100 Mm of the footpoint.}
    \label{fig:fig_inclination_angles}
\end{figure*}


To interpret the Doppler shifts near the pseudostreamer footpoints in terms of outflows or downflows, we use LFFF extrapolations obtained for understanding the magnetic topology of the pseudostreamer as described in section \ref{sec:PS_magnetic_topology}. Figure~\ref{fig:fig_inclination_angles}(a) shows the AIA 171~\AA\ emission, with contours representing the reprojected blueshift regions derived from the SPICE O VI 1032 Doppler maps. We select two boxes near these contours to determine the inclination angles of the magnetic field lines originating from the regions where the Doppler shifts are observed. The extrapolated field lines originating from these boxes are shown in panel (b). Using the 3D coordinates of the extrapolated field lines, we calculate the dot product between the Solar Orbiter LOS direction and individual field line segments. Only field line segments below 100~Mm are considered, corresponding to the height range where the blueshifts contours can be located. Panel (c) presents the distribution of angles between local tangent to field lines and the Solar Orbiter LOS for field lines originating from Boxes A and B. The Solar Orbiter LOS is obtained using the NAIF SPICE kernels \citep{1996Acton}.


The distributions of these angles from both regions are strongly skewed toward values greater than 90$^{\circ}$. Specifically, 63\% and 74\% of the field line segments exhibit angles exceeding 90$^{\circ}$ for Boxes A and B, respectively. This indicates that the magnetic structures near the pseudostreamer footpoints are predominantly inclined away from the Solar Orbiter LOS. Consequently, the observed blueshifts near the base of the pseudostreamer are more likely to represent downflowing plasma rather than outflows.

Based on distribution of these angles, we also estimate the dominant orientation of the magnetic structures near the footpoints relative to the plane of the sky, providing a rough estimate of the possible projection effect on the measured PD speeds. We find that, due to projection effects, the measured PD speeds could be underestimated by up to $\sim40\%$.

\subsection{Abundance analysis using SPICE}

\begin{figure*}
    \centering
    \includegraphics[width=1\linewidth,clip,trim=0cm 0cm 0cm 0cm]{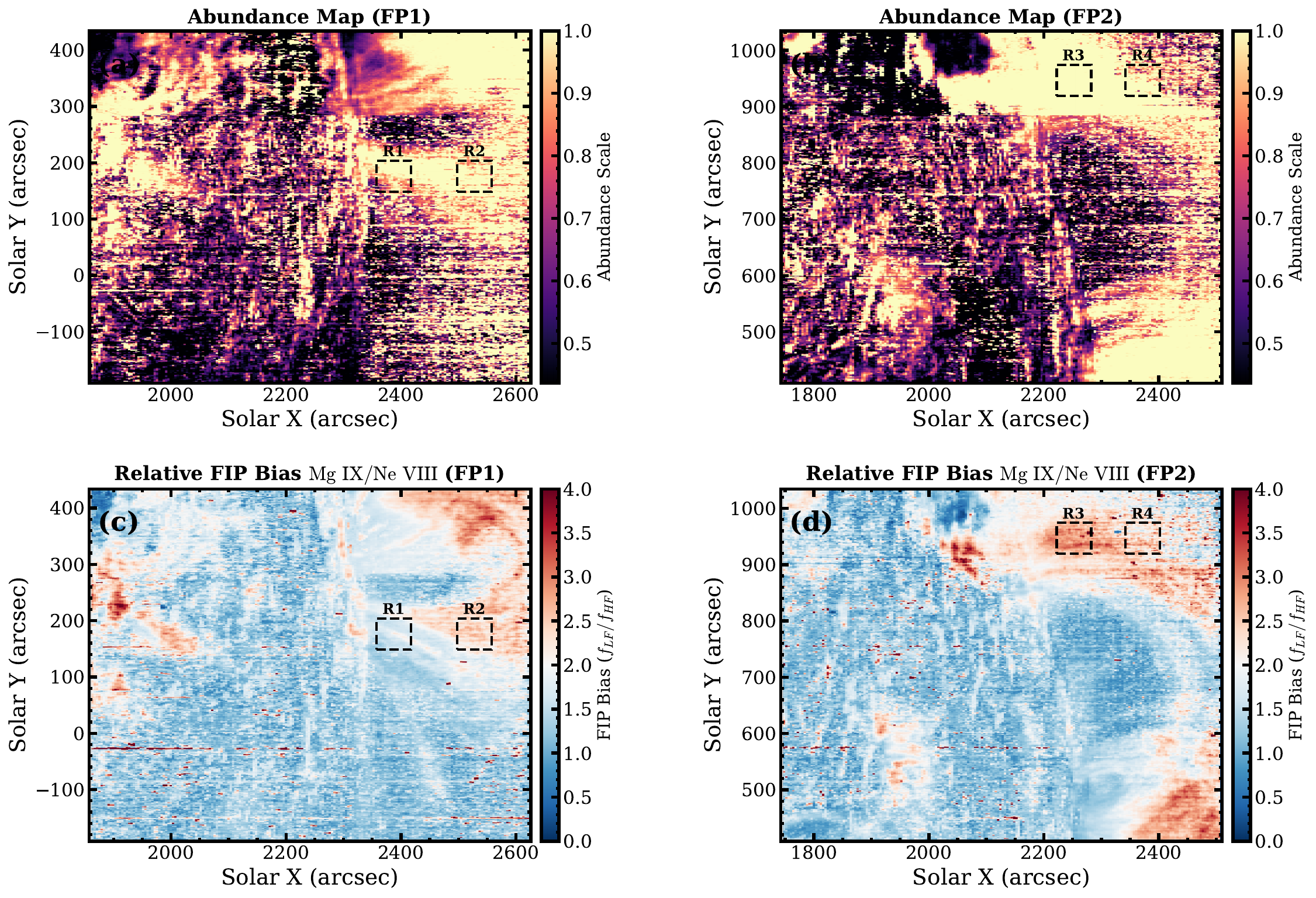}
    \caption{Abundance and relative FIP bias maps for the pseudostreamer footpoints. (a)–(b) Spatial distribution of the elemental abundances for FP1 and FP2, derived from a simultaneous inversion of the $DEM$ and varying abundance levels. A value of 0 represents photospheric abundances, while a value of 1 represents coronal abundances. (c)–(d) Maps of the relative FIP bias ratio ($\mathrm{Mg\ IX} / \mathrm{Ne\ VIII}$) corresponding to FP1 and FP2. The labeled regions (R1–R4) identify the specific ROIs analyzed near the pseudostreamer boundaries.}
    \label{fig:fig6_spice_abundances}
\end{figure*}

The spectral lines available in SPICE observations cover plasma temperatures that do not extend significantly beyond 1 MK under quiet-Sun conditions. Unlike Extreme Ultraviolet Spectrometer \citep[EIS;][]{2007Culhane}, SPICE does not provide sufficient spectral coverage from a single element to perform an emission measure analysis independently. Nevertheless, SPICE observes multiple spectral lines spanning a range of formation temperatures from different elements, which can be effectively exploited to constrain elemental abundances in active region plasma \citep{2022Brooks}.

We utilizes a new technique to constrain photospheric and coronal abundances with SPICE which is first presented in \cite{2026Molnar} and will be described in detail in an upcoming article. The method is based on the modeling of the line intensity by estimating the differential emission measure (DEM) and abundances simultaneously. The intensity of an optically thin spectral line can be written as,

\begin{equation}
    I(\lambda_{ij}) = A_Z \int_{LOS} C(T, n_e) \, DEM(T) \, dT
\end{equation}

The variable $A_Z$ in the equation denotes the elemental abundance of element $Z$ relative to hydrogen, defined by the ratio $A_Z = N_Z / N_H$. The term $C(T, n_e)$ signifies the contribution function, which incorporates the atomic physics of the specific transition and is a function of both the local electron temperature $T$ and electron density $n_e$. Finally, $DEM(T)$ stands for the Differential Emission Measure, which indicates the amount of plasma along the line of sight (LOS) as a function of temperature.

We calculate the DEM using the open-source algorithm developed by \cite{2020Plowman, 2024Plowman_Emtoolkit} which performs robust inversions by adding additional constraints on the DEM solutions. We utilize the spectral lines from SPICE in temperature range between log T = [4.8,6.0] to perform the DEM analysis. The contribution functions of the spectral lines are calculated assuming coronal density of 10$^{9}$ cm$^{-3}$ using \texttt{fiasco} \citep{2025Barnes} which interfaces with the CHIANTI atomic database for atomic calculation. The photospheric and coronal contribution functions are computed for the spectral lines utilized in the DEM estimation using CHIANTI v8.0.7 \citep{1997Dere} and are shown in the Figure \ref{fig:appendix_fig2}. We note that there is no significant difference in contribution functions compared to those derived using CHIANTI v11 for SPICE lines \citep{2026Molnar}.  To maintain the validity of the optically thin assumption, we have excluded emission from optically thick spectral lines, such as $\text{H I}$ 1025, $\text{O II}$ 1027 and $\text{C III}$ 977 from the DEM estimation process. 

To determine plasma abundances from SPICE observations, we employ an approach that treats abundance as a free parameter within the DEM inversion. We define a linear abundance space spanning from a photospheric model \citep{2011Caffau} to a coronal model \citep{1999Fludra}. For each pixel in SPICE rasters, the DEM(T) is computed across this abundance gradient, and the value that minimizes the $\chi^2$ statistic is identified as the abundance. Figure \ref{fig:fig6_spice_abundances} (a) and (b) illustrates the abundance maps for regions FP1 and FP2 derived using the aforementioned algorithm, where abundance values are scaled such that $0$ represents photospheric levels and $1$ represents coronal levels. To estimate the elemental abundances near the pseudostreamer boundaries, we selected four regions of interest (ROIs), labeled R1 through R4, as illustrated in Figures \ref{fig:fig6_spice_abundances}(a) and (b). The mean abundance scales for regions R1–R4 are 0.94, 0.98, 0.99, and 0.97, respectively, with corresponding standard deviations of 0.09, 0.05, 0.01, and 0.07. These results indicate that the plasma at the pseudostreamer boundaries consists predominantly of coronal-like abundances, in contrast to the photospheric or near-photospheric abundances typically found in coronal holes \citep{2011Brooks}.

\begin{figure*}[!ht]
    \centering
    \includegraphics[width=1\linewidth,clip,trim=0cm 0cm 0cm 0cm]{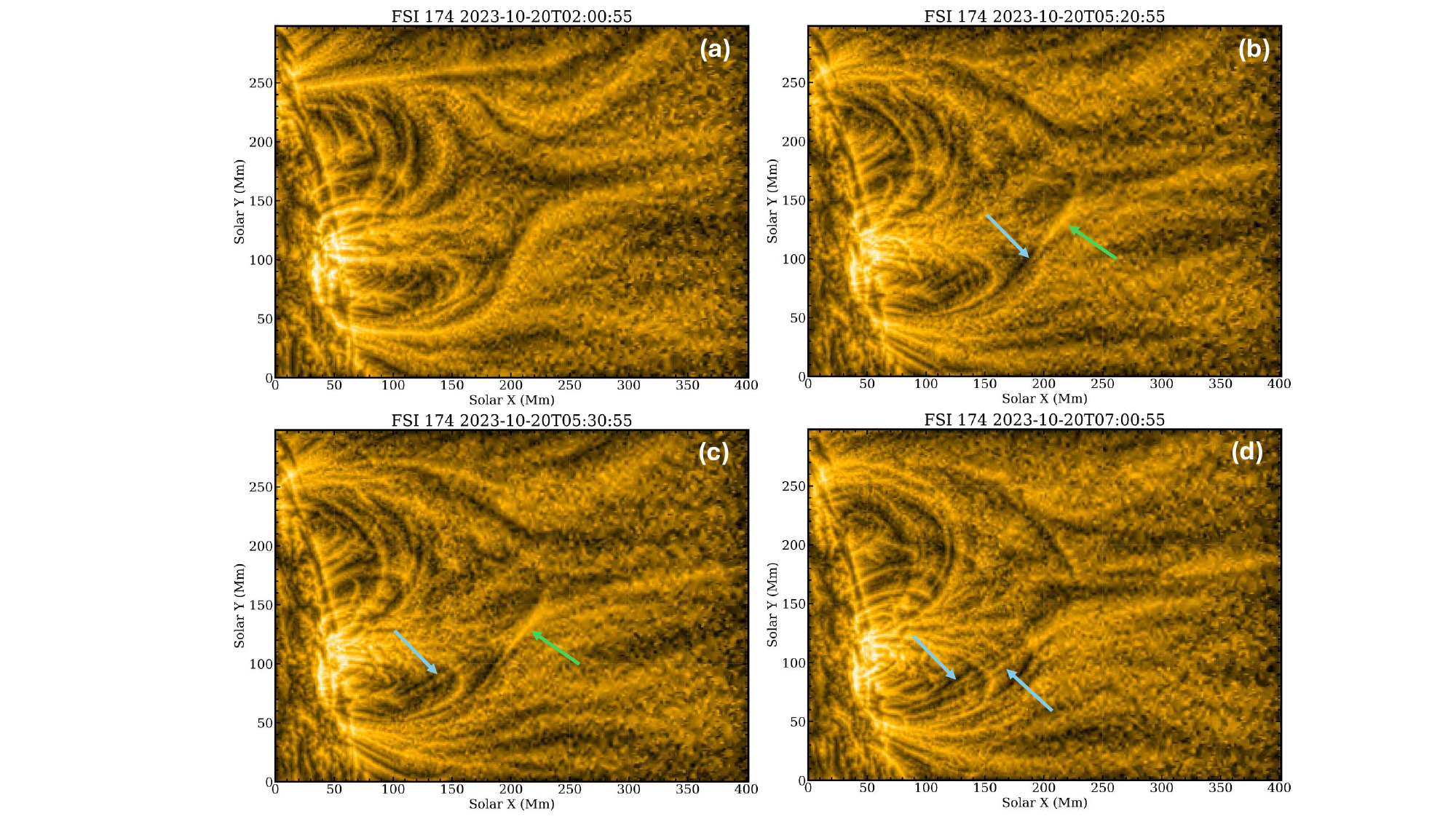}
    \caption{Evolution and interaction within the pseudostreamer cusp. The multi-panel sequence illustrates the morphological evolution of the pseudostreamer and the subsequent emergence of plasma downflows. The green arrows identify an elongated, localized intensity enhancement at the cusp, while the cyan arrows shows the trajectory of the resulting downflowing materials toward the solar surface.}
    \label{fig:fig7_fsi_middle_corona}
\end{figure*}

As an independent check of the simultaneous DEM and abundance inversion method described above, we also estimate the relative FIP bias using the Mg IX 706/Ne VIII 770 line intensity ratio. Mg IX originates from a low-FIP element, while Ne VIII originates from a high-FIP element, making their intensity ratio a useful diagnostic of relative abundance variations. 

The relationship for the relative FIP bias can be expressed as \citep{2019Zambrana},
\begin{equation} \label{eq1}
   \frac{f_{LF}}{f_{HF}} = \frac{I_{LF}}{I_{HF}} \left ( \frac{A_{LF}^{Ph}}{A_{HF}^{Ph}}\frac{<C_{LF}(T) DEM(T)>}{<C_{HF}(T) DEM(T)>} \right) ^{-1}
\end{equation}

where, $f_{LF}$ and $f_{HF}$ denote the FIP biases for the low-FIP and high-FIP elements, respectively. $I_{LF}$ and $I_{HF}$ are the observed intensities of the selected spectral lines. $A_{LF}^{Ph}$ and $A_{HF}^{Ph}$ represent the photospheric abundances of the low-FIP and high-FIP elements. We use the photospheric response function for these spectral lines as contribution function. To estimate the relative FIP bias, we derive the DEM(T) using spectral lines from high-FIP elements only. The spectral lines from high-FIP and low-FIP elements used in this analysis are shown in Figure \ref{fig:appendix_fig2}. 

Applying Equation \ref{eq1}, we produce the spatial variation of the relative FIP bias ratio (Mg IX / Ne VIII) for FP1 and FP2, as shown in Figures \ref{fig:fig6_spice_abundances}(c) and (d). The average relative FIP ratios are estimated within the same ROIs used for the simultaneous DEM and abundance inversion analysis. For these regions, the mean relative FIP ratios are 1.7$\pm$ 0.2, 2.3$\pm$ 0.2, 2.8$\pm$ 0.3, and 2.4 $\pm$ 0.3, respectively. These values demonstrate that Magnesium is enhanced by a factor of approximately 1.7 to 2.8 relative to Ne within the base and boundary regions of the pseudostreamer. 

Several caveats must be considered when interpreting the Mg IX 706/Ne VIII 770 FIP ratio as an abundance diagnostic. The contribution functions of Mg IX 706 and Ne VIII 770 do not have a good temperature overlap, meaning the two lines do not sample identical plasma, and the derived ratio is therefore sensitive to the shape of the DEM in the intervening temperature range. Furthermore, Ne VIII possesses a pronounced high-temperature tail in its ionization fraction that can influence the measured FIP bias. However, previous studies have demonstrated the utility of the Mg IX/Ne VIII ratio for abundance diagnostics with SPICE in active regions \citep{2024Varesano,2025Varesano}.

An additional uncertainty on the estimation of the abundance can arise from LOS integration, particularly because the pseudostreamer is observed near the solar limb. The optically thin emission measured by SPICE may include contributions from multiple overlapping structures with different plasma compositions. Although the DEM analysis accounts for the temperature distribution of the emitting plasma along the LOS, the abundance inversion assumes a common abundance model for the LOS integrated emission. Consequently, LOS superposition can influence the inferred abundances and their apparent distribution. However, the magnitude of this effect cannot be quantified with the present observations.

\subsection{Dynamics of the pseudostreamer near the cusp region}
To investigate the dynamics near the cusp region in the corona that facilitate this process, we utilize a time series of FSI observations spanning from 2023-10-19 22:10:55 UT to 2023-10-21 03:50:55 UT. To mitigate instrumental jitter and ensure spatial alignment between different frames, we reprojected the FSI data onto the initial frame of the sequence using the SunPy \texttt{reproject} and \texttt{SphericalScreen} modules. Subsequently, these images were enhanced using the WOW algorithm to reveal fine-scale structures and morphological changes within the pseudostreamer, although the analysis using $x-t$ maps is performed using aligned level 2 intensity images. The evolution of the pseudostreamer cusp on 2023-10-20 is illustrated in Figure \ref{fig:fig7_fsi_middle_corona}. 

Figure \ref{fig:fig7_fsi_middle_corona} (a) presents FSI 174 \AA\ a snapshot of the pseudostreamer during a period of quiescence, where no clear interaction is observed between the open field lines forming the pseudostreamer boundaries and the underlying closed magnetic structures. At approximately 05:20\,UT, a localized brighter region compared to background structures appears at the pseudostreamer cusp (indicated by the green arrow in panel (b)). Coincidentally with the appearance of this bright region, faint downflowing material is observed originating from this region and moving toward the solar surface (cyan arrow, panel b). The subsequent frame in panel (c) reveals an additional downflow originating from the same bright region (indicated by cyan arrow). These recurring downflowing materials continue to emerge from this single region until $\sim$ 08:00 UT and propagate toward the solar surface (See the online animation associated with Figure \ref{fig:fig1_fsi_context}). 

\begin{figure*}
    \centering
    \includegraphics[width=1\linewidth,clip,trim=0cm 0cm 0cm 0cm]{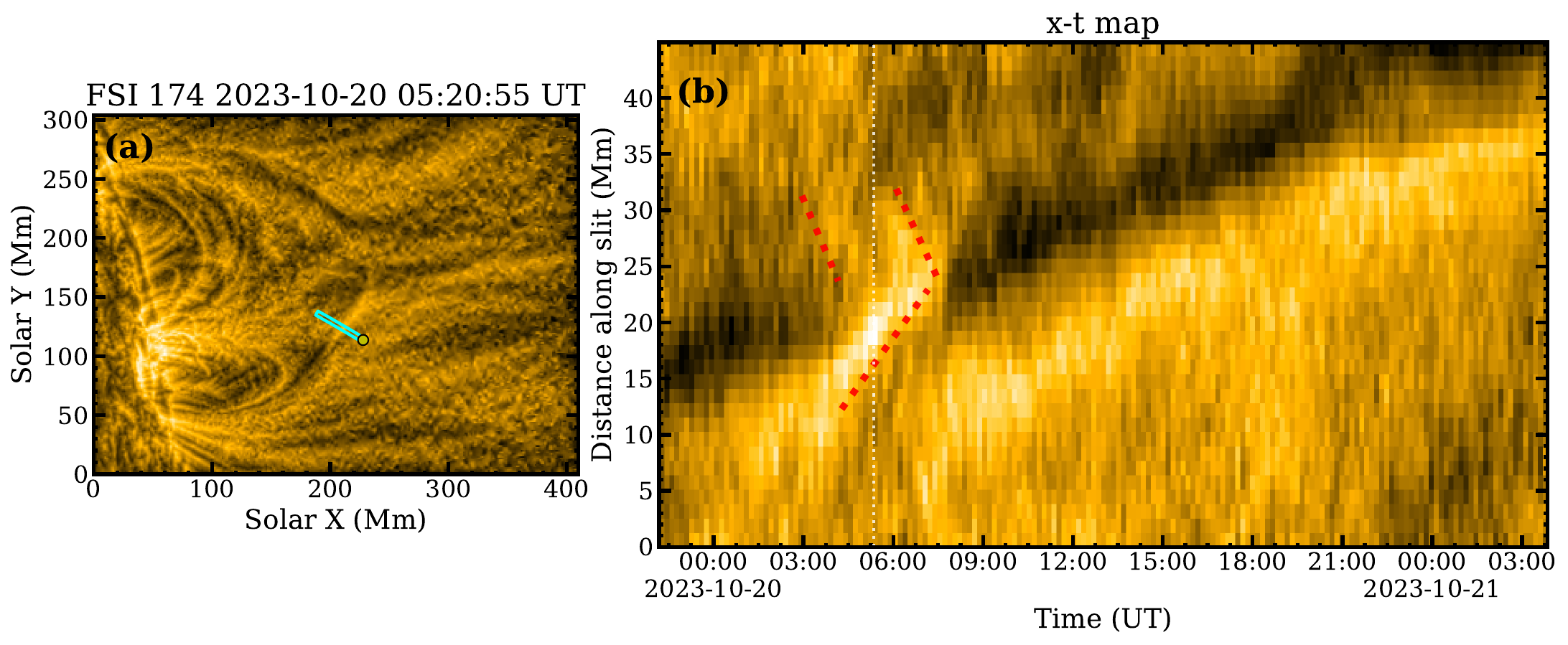}
    \caption{Observational evidence of interaction at the pseudostreamer cusp. (a) FSI 174 \AA\ context image showing the orientation of the artificial slit (cyan), with a yellow marker indicating the start of the slit which is the position 0 in the $x-t$ map. (b) The corresponding $x-t$ map generated from the slit. The white dotted vertical line marks the onset of the localized bright region and the initial faint downflow mentioned in the text and also shown in Figure \ref{fig:fig8_downflow1}. Red dashed lines serve as visual guides to highlight the converging coronal structures approaching the interaction region. }
    \label{fig:fig_interacting_structures}
\end{figure*}

To investigate the dynamics driving these downflows, we positioned a three-pixel wide artificial slit (indicated in cyan) nearly perpendicular to the elongated, localized bright region near the cusp, as shown in Figure \ref{fig:fig_interacting_structures}(a). The resulting $x-t$ map is presented in panel (b). The $x-t$ map is starting close to the outer boundary as indicated by yellow marker on the slit. In this $x-t$ map, the white dotted line marks the onset of the localized bright region and the initial downflow first identified in Figure \ref{fig:fig7_fsi_middle_corona}(b).

Prior to the appearance of the localized bright region and first downflow, structures near the pseudostreamer boundary are observed drifting slowly toward those inside the dome. This drift is visible in the $x$--$t$ map along the red dashed line starting around 03:00 UT at $\sim$30~Mm. By the time the first downflow occurs, the boundary structures and faint drifting structure from interior appear visibly close, though it is not possible to determine from the images alone whether they have actually merged. This limitation likely reflects the dynamic background, multiple structures along the LOS, and plasma moving in and out of the FSI 174 passband, which together make it difficult to resolve individual interacting components at the interaction site. At later times, a second structure from the interior becomes clearly resolvable, approaching the initially drifting boundary structure. The time interval during which these structures appear to merge coincides with several subsequent downflows, one of which is shown in Figure~\ref{fig:fig8_downflow2}. Both approaching features are marked by red dashed lines, and their projected approach speed lies in the range of 1--2~km~s$^{-1}$. Since the slit spans both the boundary and the interior of the dome, these observations suggest that the localized bright region and subsequent downflows arise from interactions between open and closed field lines.

\begin{figure*}
    \centering
    \includegraphics[width=1\linewidth,clip,trim=0cm 0cm 0cm 0cm]{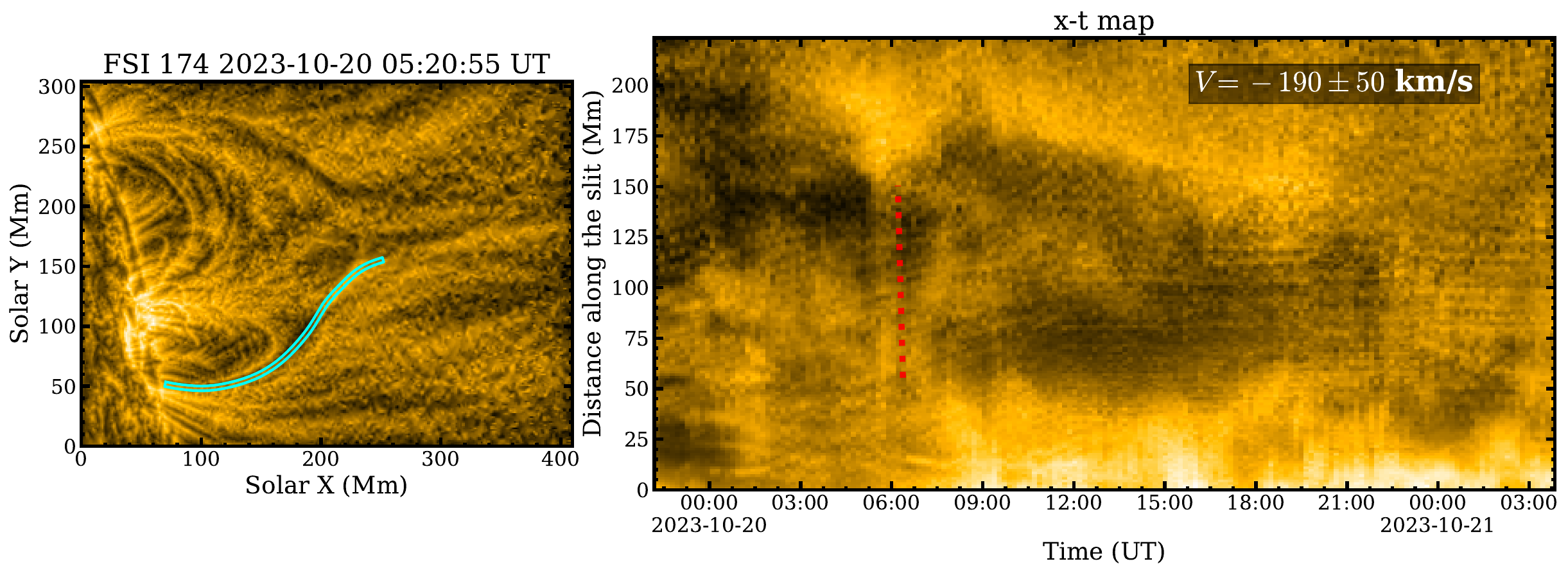}
    \caption{Characterization of plasma downflows along curved trajectories. (a) FSI $174$ \AA\ context image depicting the orientation of the curved artificial slit (cyan) used to track the downflow. (b) The resulting $x-t$ map generated along this curved path. The red dashed lines provide a visual guide to the trajectory of the faint downflowing plasma. The mean projected speed, derived from linear fits to the feature, is labeled within the $x-t$ map.}
    \label{fig:fig8_downflow1}
\end{figure*}

\begin{figure*}
    \centering
    \includegraphics[width=1\linewidth,clip,trim=0cm 0cm 0cm 0cm]{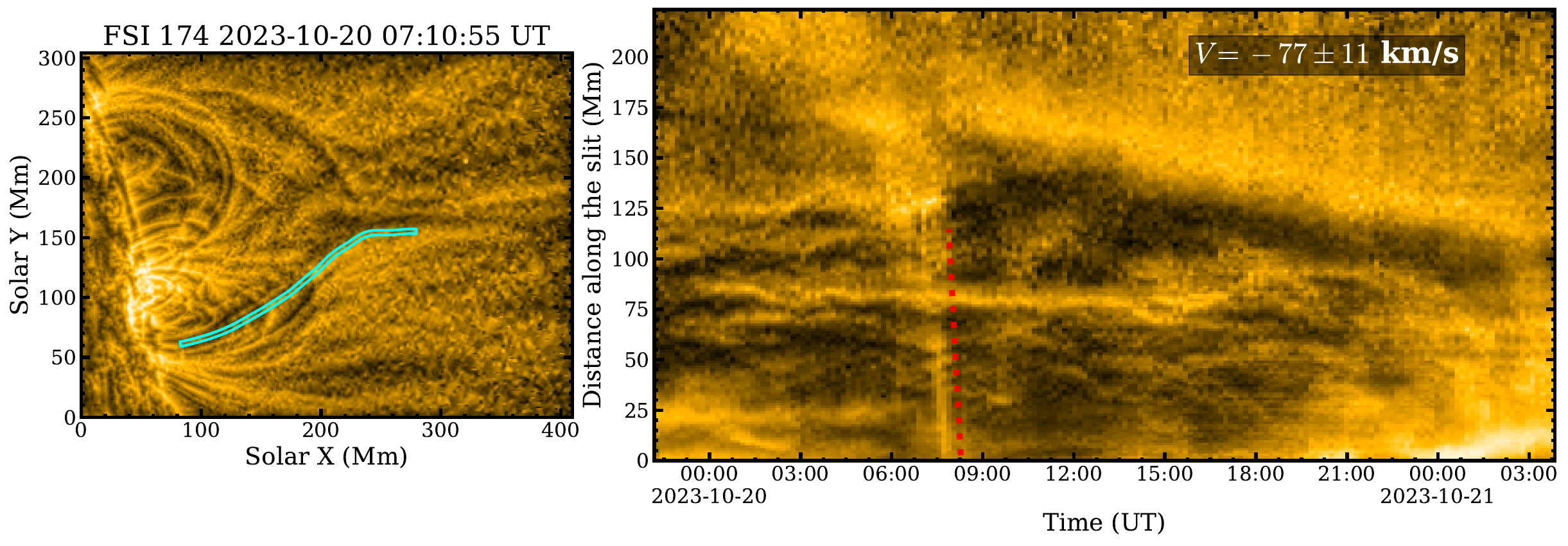}
    \caption{Same as Figure \ref{fig:fig8_downflow1}, but depicting a downflow event originating at a later time and following a different curved trajectory.}
    \label{fig:fig8_downflow2}
\end{figure*}

To track the downflows resulting from these interactions and estimate their speeds, we placed three-pixel wide curved artificial slits along their observed paths, as illustrated in panel (a) of Figures \ref{fig:fig8_downflow1} and \ref{fig:fig8_downflow2}. The corresponding $x-t$ maps are presented in panel (b) of each figure.

In Figure \ref{fig:fig8_downflow1}(b), a faint downflow is visible, although it is partially obscured by the background emission. This feature represents the initial downflow emerging from the interaction site described previously. To highlight this downflow, a time-shifted dashed red line is included as a visual guide. We estimated the propagation speed of the downflow by manually selecting coordinates along the feature in the $x-t$ map multiple times and applying a linear fit to these points. The resulting mean projected speed and its standard deviation are displayed within the $x-t$ maps. The associated measurement error is relatively large due to the large uncertainty associated with manually selecting points on a fainter feature. The speed of this fainter downflow is 190$\pm$50 km s$^{-1}$.

Figure \ref{fig:fig8_downflow2} provides an example of a subsequent downflow which is brighter than background compared to previous downflow event and observed very clearly in the $x-t$ map. This event occurred at a later time, when the drifting structures from the boundary and the interior of the dome have reached a closer proximity and are most likely interacting with each other.  

\section{Discussion} \label{sec:discussion}

In this study, we investigate the base and cusp regions of a pseudostreamer to understand the generation of the solar wind using Solar Orbiter observations. Utilizing high-resolution imaging from the HRI$_{\text{EUV}}$, we identified the presence of periodic PDs near the pseudostreamer base. Simultaneous SPICE observations provided a detailed characterization of the composition and Doppler signatures near the footpoints, revealing downflows and coronal-like abundances at the base and boundaries of the pseudostreamer. We further tracked the morphological evolution of magnetic structures near the pseudostreamer cusp and identified the subsequent emergence of plasma downflows originating from the cusp region using FSI 174 passband observation.

The speed distribution of PDs spans a range of $27$--$250$~km~s$^{-1}$, and they are periodic in nature. A significant fraction of the PDs have speeds which is consistent with the local sound speed at coronal temperatures of $\sim 0.8$~MK ($\sim 130$~km~s$^{-1}$) \citep{2025Tripathy, 2025Baweja}, suggesting they may be slow magnetoacoustic waves. However, a few PDs reach high speeds up to $250$~km~s$^{-1}$, nearly twice the sound speed at this temperature, and are unlikely to share the same wave interpretation unless they originate from hotter plasma. They may instead represent a separate population, possibly plasma flows. Similarly, slow PDs in the speed distribution can be interpreted as flows. Still, distinguishing PDs as magnetoacoustic waves or as plasma flows generated by magnetic reconnection remains an active debate \citep{2012McIntosh, banerjee_magnetohydrodynamic_2021,2026A&A...708A.180H}.

Using HRI$_{\text{EUV}}$, \citet{2023Chitta} showed that the darkest regions of coronal holes harbor picoflare jets capable of sustaining the solar wind in plume and inter-plume structures. \citet{2025_chitta_pico} further proposed that these jets are sources of both the fast and slow solar wind, with their velocities mediated by the expansion factors of the open field. Picoflare jets have characteristic speeds of $\sim100$~km~s$^{-1}$, comparable to the lower end of our PD distribution. While picoflare jets in coronal holes are known to be repetitive, they lack a defined periodicity \citep{2023Chitta}. This contrast in temporal structure, more than in speed, suggests that the PDs observed here may have a distinct physical origin from coronal hole picoflare jets. 

The possible wave interpretation does not rule out a flow contribution, and we can place a quantitative bound on it. Adopting a mass density of $\rho = 3.7 \times 10^{-16}$~g~cm$^{-3}$ (corresponding to $n_{\text{e}} \sim 2 \times 10^{8}$~cm$^{-3}$; \citealt{2011Wilhelm}), the mean PD speed of $121$~km~s$^{-1}$, and a coronal hole area fraction of 0.1 \citep{2023Chitta}, we estimate the filling factor required for the PDs to supply the total solar wind mass flux. The PDs analyzed here require a filling factor of approximately 0.04. We emphasize that this provides a ballpark estimate of the filling factor required for PDs to contribute to the total solar wind, rather than a description of the pseudostreamer as a source region. The actual mass flux budget for pseudostreamer related solar wind from PDs depends on the open flux fraction and the filling factor of PDs at the pseudostreamer boundary, which are not well constrained here.

Using wide-field mosaic observations of the low-to-middle corona from the Solar Ultraviolet Imager (SUVI), \citet{2021SeatonNatAs} identified small-scale, rapid outflows in open-field regions with speeds of 50–150 $\text{ km s}^{-1}$. These outflows showed no clear connection to global coronal reconfigurations and were instead linked to small-scale jetting activity in the low corona. The PDs we identify here have comparable speeds ($\sim$121~$\text{ km s}^{-1}$), occupy similarly open or quasi-open field regions, and have been associated with low-coronal reconnection signatures, suggesting they may be the same phenomenon observed at different heights. However, the 10-minute cadence of our FSI observations inherently limits the tracking of such rapid features. 

In the lower corona, SPICE observations reveal downflows at the base of the pseudostreamer in spectral lines formed at transition region temperatures. Similar downflows in lines with formation temperatures $<$ 1 MK have previously been reported at active region boundaries and attributed to different mechanisms: (i) the draining and cooling of upward-propagating coronal plasma \citep{2012McIntosh}, and (ii) interchange reconnection between open and closed magnetic field lines in the upper transition region or low corona \citep{2021Barczynski}. Our FSI observations reveal an additional possibility. Downflows originating high in the corona at the pseudostreamer cusp propagate toward the low corona, where the descending plasma can cool to transition region temperatures and contribute to the downflows seen by SPICE. This scenario is similar to coronal condensations and rain produced at the sites of high-altitude magnetic dips and null-points \citep[][]{2018ApJ...864L...4L,2019ApJ...874L..33M}. How frequently such reconnection occurs in the high corona, and whether it is sufficient to account for the persistent downflows observed at the active region boundaries, remains to be investigated.

Our analysis showed that the pseudostreamer boundaries exhibit coronal-like abundances and elevated FIP bias, consistent with observations at the upflow regions of AR boundaries \citep{2011Brooks, 2013Baker, 2014Culhane, 2015Brooks}. While previous studies have focused on these enhancements within ARs themselves, our results extend this picture to the larger-scale pseudostreamer topology. However, the coronal composition at AR upflows is not universal. \citet{2023Harra} reported upflows close to a sunspot umbra in an AR that instead showed photospheric abundances, attributed to short, dynamic, low-lying loops that do not retain plasma long enough for FIP fractionation to develop. The detection of coronal-like abundances along the pseudostreamer boundaries in our observations therefore implies that the open flux at the boundary is fed by plasma residing in longer-lived closed structures. The coronal abundance plasma extends beyond the apparent closed loop boundary of the pseudostreamer identified in FSI 174 \AA\ images.  The projected extent of enhanced abundance plasma increases with height, from approximately 19 to 50 Mm. These scales are comparable to the 30--60 Mm FIP bias transition regions reported across coronal hole boundaries \citep{2025Koukras}. \citet{2026Wilkins} also found composition enhancements concentrated within $\sim$25 Mm surrounding open--closed boundaries.

At AR boundaries, the secondary components of upflowing plasma observed in hot coronal emission lines have been linked to upward PDs \citep{2011Tian, 2012McIntosh}, with the upflows themselves proposed to arise from interchange reconnection between open and closed field lines in the low corona \citep{2009Baker, 2021Barczynski}. This process releases fractionated, closed loop plasma onto open magnetic fields, imparting a coronal-like composition to the released material. If the PDs identified in our study represent the same upflowing plasma seen at AR edges, they could carry this fractionated composition outward along the open flux of the pseudostreamer and emerge as the slow solar wind detected in-situ on pseudostreamer connected field lines \citep{2004Neugebauer, 2012Crooker, 2023Lynch}   

In parallel, FSI observations reveal episodic downflows originating from the pseudostreamer cusp at $\sim 1.25$~R$_{\odot}$, with measured projected speeds
of $77 \pm 11$~km~s$^{-1}$ and $190 \pm 50$~km~s$^{-1}$. The observed gradual
convergence of coronal structures near the cusp, followed by a localized intensity enhancement and subsequent downflows, is consistent with a possible interchange reconnection scenario between the closed structures beneath the pseudostreamer cusp and the surrounding open field. Similar dynamics have been reported in middle corona observations of the S-web \citep{2023Chitta_sweb}. \citet{2023Chitta_sweb} reported downflows from interacting S-web structures at heights of $2$--$2.65$~R$_{\odot}$, considerably higher than our observations, which may reflect the lower cusp height of the pseudostreamer studied here. \citet{2024Alzate} also observed inward streamer flows at $\sim 1.8$~R$_{\odot}$ using white-light coronagraphs, but those flows followed eruptive events, whereas our downflows occur under relatively quiescent conditions.

Recent MHD simulations by \citet{2025Sahel} show that gas pressure imbalances between neighboring closed magnetic arcades can drive their expansion against
the surrounding open field, leading to a current sheet formation and intermittent interchange reconnection near pseudostreamer cusps, even without imposed photospheric driving. The observed cusp evolution, particularly the convergence of coronal structures, is qualitatively consistent with the reconnection-driven dynamics predicted by these simulations, providing a plausible physical framework for interpreting our observations. Furthermore, the measured downflow speeds are comparable to those reported for reconnection-associated downflows by \citet{2020Patel}. Assuming a representative coronal Alfv\'en speed of $\sim$1000 km s$^{-1}$, as adopted in their study, our measured projected speeds are sub-Alfv\'enic. Reconnection outflows are expected to have near-Alfv\'enic speeds close to the reconnection site but can slow down as they propagate away from it. Thus, the observed sub-Alfv\'enic downflow speeds are consistent with a reconnection scenario. 

These downflows should also transport coronal-composition plasma from the cusp to the low corona along open-closed boundary. Combined with the upward-propagating plasma discussed above, this suggests that the coronal-like abundances at the pseudostreamer boundary may reflect a mixture of two contributions: fractionated plasma arriving from the base via upflows, and fractionated plasma descending from the cusp. However, more case studies of pseudostreamers using the coordinated observations from different instruments will be needed to validate this dual-contribution picture and the broad applicability of our findings.

\section{Conclusions} \label{sec:conclusions}

We present a comprehensive multi-instrument analysis of a pseudostreamer observed using Solar Orbiter. This study integrates footpoint dynamics, elemental abundance, and morphological evolution near the cusp to provide a detailed view of solar wind generation within a pseudostreamer. Our primary findings are summarized as follows:

\begin{enumerate}
    \item We identified periodic PDs at the base and along the boundary of the pseudostreamer, with speeds of $27$--$250$~km~s$^{-1}$ (mean $121$~km~s$^{-1}$) and an average periodicity of $11.7 \pm 2.5$~min. If these PDs represent mass flows, they could supply mass to the solar wind emerging from the pseudostreamer. 
    
    \item The pseudostreamer boundaries are characterized by coronal-like abundances and enhanced FIP bias. By extending these inner coronal composition measurements to large-scale off-limb structures, we identify pseudostreamer base and boundaries as source locations of plasma with slow wind composition.
    
    \item We characterize episodic plasma downflows originating from the pseudostreamer cusp at $\sim 1.25$~R$_{\odot}$. These downflows are consistent with interchange reconnection between the closed field structures and the surrounding open field in the pseudostreamer. 
\end{enumerate}

Together, the downflows at the base, the downflows from the cusp, and the periodic PDs along the boundaries suggest that both inner and middle corona processes are contributing to the origin of solar wind in the pseudostreamer. Future high-cadence spectroscopic and imaging observations that cover the low and middle corona will be critical to track the PDs and cusp dynamics which may refine our models of slow solar wind generation from pseudostreamer topologies.

\begin{acknowledgments}
The authors thank the anonymous referee for constructive suggestions which improved the manuscript. Solar Orbiter is a space mission of international collaboration between ESA and NASA, operated by ESA. The development of the SPICE instrument was funded by ESA and ESA member states (France, Germany, Norway, Switzerland, United Kingdom). The SPICE hardware consortium was led by Science and Technology Facilities Council (STFC) RAL Space and included Institut d’Astrophysique Spatiale (IAS), Max-Planck-Institut für Sonnensystemforschung (MPS), Physikalisch-Meteorologisches Observatorium Davos and World Radiation Center (PMOD/WRC), Institute of Theoretical Astrophysics (University of Oslo), NASA Goddard Space Flight Center (GSFC) and Southwest Research Institute (SwRI). The EUI instrument was built by Centre Spatial de Li\`ege (CSL), IAS, MPS, Mullard Space Science Laboratory/University College London (MSSL/UCL), PMOD/WRC, Royal Observatory of Belgium (ROB), and Laboratoire Charles Fabry, Institut d'Optique (LCF/IO) with funding from the Belgian Federal Science Policy Office (BELSPO/PRODEX PEA 4000106864 and 4000112292); the Centre National d’Etudes Spatiales (CNES); the UK Space Agency (UKSA); the Bundesministerium fu\"{u}r Wirtschaft und
Energie (BMWi) through the Deutsches Zentrum fu\"{u}r Luftund Raumfahrt (DLR); and the Swiss Space Office (SSO). The effort at SwRI for Solar Orbiter SPICE are supported by NASA under GSFC subcontract \#80GSFC20C0053 to Southwest Research Institute. A.K.S, V.P and L.P.C acknowledges the DAAD-DST funding for ``SOLWIND" Project. R.P. is supported by NASA Solar Orbiter Guest Investigator Grant number 80NSSC24K1243. L.P.C. gratefully acknowledges funding from the European Research Council (ERC) under the European Union's Horizon Europe research and innovation programme (grant agreement No. 10103984 -- project ORIGIN). R.B. acknowledges the financial support received from the DST-INSPIRE Fellowship Programme  DST/INSPIRE Fellowship/2021/IF210402). M.M., D.B., and A.N.Z. thank the Belgian Federal Science Policy Office for the provision of financial support in the framework of the PRODEX Programme of ESA under contract numbers 4000143743, 4000145189, and 4000147286.
\end{acknowledgments}

\software{numpy~\citep{numpy2020}, 
          scipy~\citep{Scipy2020}, 
          astropy~\citep{2022ApJ...935..167A}, 
          sunpy~\citep{sunpy_community2020}, 
          fiasco~\citep{2025Barnes}, 
          Chianti~\citep{1997Dere,ChiantiPy},
 EMToolkit~\citep{2024Plowman_Emtoolkit},
          }

\bibliography{PS_dynamics.bib}{}
\bibliographystyle{aasjournalv7}

\clearpage
\appendix

\begin{figure*}[!ht]
    \centering
    \includegraphics[width=1\linewidth,clip,trim=0.0cm 0cm 0cm 0cm]{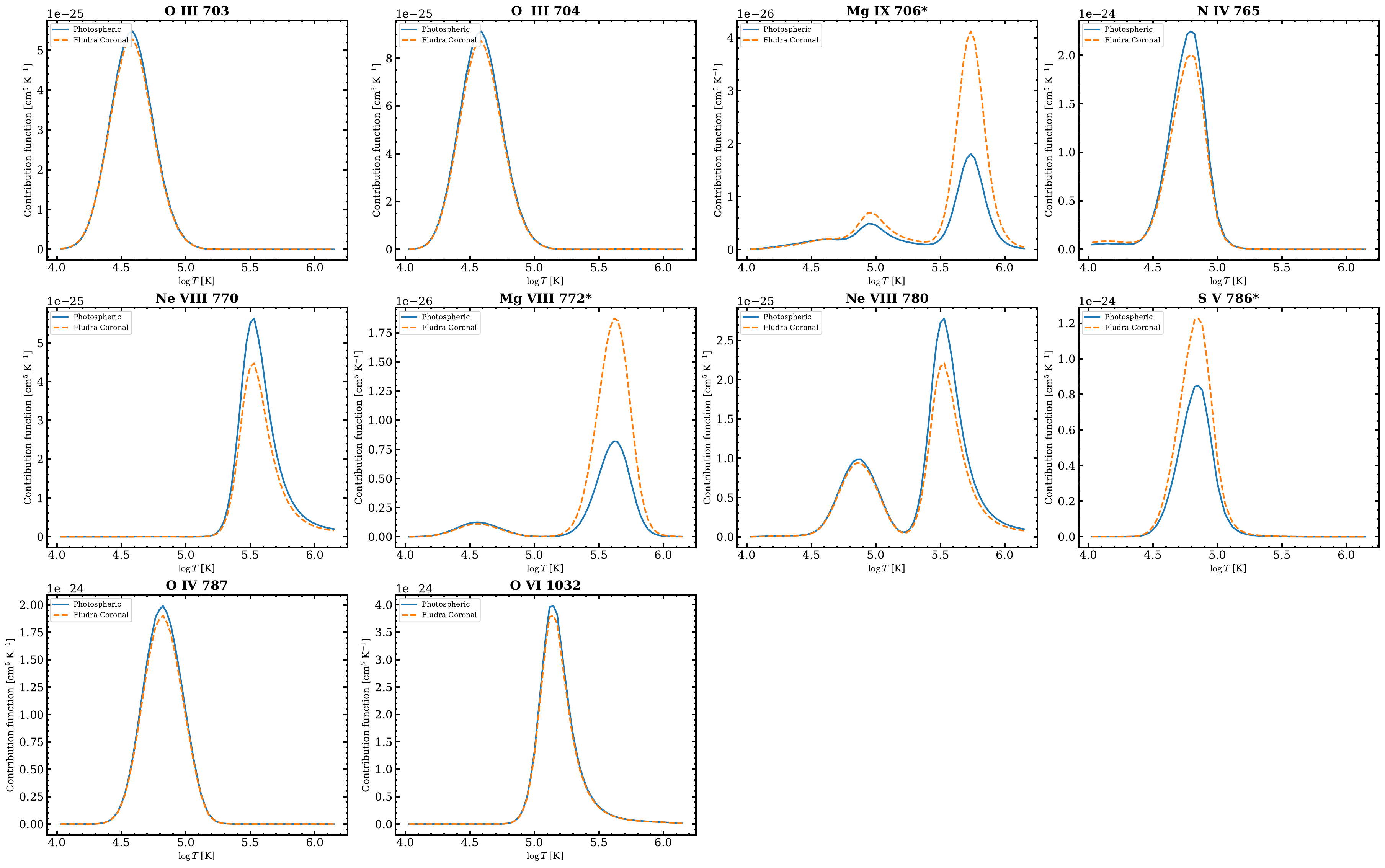}
    \caption{Temperature response functions for the SPICE spectral lines (in $\text{\AA}$) used in this study, as derived from the CHIANTI database. The different colored curves represent the contribution functions calculated using photospheric and coronal abundance models. Linearly distributed values between these curves are used for the simultaneous DEM and abundance inversion. For the relative FIP bias estimation, the DEM($T$) is calculated using only spectral lines from high-FIP elements, excluding those from low-FIP elements, which are marked with asterisks (*). }
    \label{fig:appendix_fig2}
\end{figure*}

\end{document}